\documentclass[%
 reprint,
 amsmath,amssymb,
 aps,
]{revtex4-2}

\usepackage{graphicx}
\usepackage{dcolumn}
\usepackage{braket}
\usepackage{bm}

\begin{document}

\preprint{APS/123-QED}

\title{Conformal transformations and ladder operators of \\Schwarzschild-Tangherlini black holes}
\author{Bertil Cold}
 \affiliation{Niels Bohr International Academy, Niels Bohr Institute, University of Copenhagen, Blegdamsvej 17, DK-2100 Copenhagen Ø, Denmark}
 \email{bertil.cold@nbi.ku.dk}
\date{\today}

\begin{abstract}
We analyze the existence of unit step ladder operators acting on a static scalar field in a Schwarzschild-Tangherlini spacetime. Assuming such operators to be sourced by a conformal Killing vector we show that they exist in three spatial dimensions only. 
This hints towards the need of higher rank conformal Killing tensors as the origin of ladder operators in higher dimensions. In four spatial dimensions we find explicitly that the ladder operators originate from a rank 2 conformal Killing tensor. In turn, this conformal Killing tensor is shown to be reducible in the sense that it consists of outer products of two conformal Killing vectors. The methods presented here may largely be generalized to arbitrary dimensions and we conjecture an expression for the reducible conformal Killing tensors which source the ladder operators in  $d=D-1\geq 3$ dimensions.
\end{abstract}

\maketitle

\section{Introduction}
The study of black hole Love numbers has evolved steadily over the years and is now in a mature state where most of the initial problems have been resolved \cite{rodríguez2026lovenumbersblackholes}. The interest in the field sprouted from the mathematical observation that the static Love numbers of Schwarzschild black holes exactly vanish \cite{Binnington_2009} along with the possibility of measuring Love numbers of compact objects with gravitational wave detectors. Different routes have been investigated to better understand the vanishing of black hole Love numbers. Among others, symmetry arguments based on ladder operators have been developed to explain the remarkable result \cite{Hui_2022,berens2025geometricsymmetriesvanishingblack,katagiri,Berens_2023}. Studies have further shown that some infinite subset of non-linear static Love numbers exactly vanish for Schwarzschild black holes \cite{De_Luca_2023,combaluzierszteinsznaider2025symmetriesvanishingnonlinearlove,parramartinez2025naturalnessvanishingblackholetides}, thus indicating that under the influence of an external static potential a non-rotating black hole is not tidally deformed. 

Things change, however, if one goes from a four-dimensional spacetime to one of arbitrary dimension, $D\geq 4$. It has previously been shown that in $D$ dimensions the vanishing of static Love numbers depends on the 'rescaled' angular momentum quantum number, $\hat{\ell}\equiv\ell/(D-3)$, such that whenever $\hat\ell$ is an integer, then the corresponding Love number vanishes \cite{Kol_2012,Hui_2022,berens2026laddersymmetrieshigherdimensional}. Tidal deformations of non-rotating black holes are therefore allowed for specific $\ell$'s. This result has also been explained in terms of ladder operators \cite{berens2026laddersymmetrieshigherdimensional,deluca2026hiddensymmetriestidallove} which nicely generalize to arbitrary dimensions. In three spatial dimensions these ladder operators are known to originate from conformal transformations of the effective metric \cite{berens2025geometricsymmetriesvanishingblack,katagiri,Hui_2022}, but this result remains to be generalized to higher dimensions \cite{berens2026laddersymmetrieshigherdimensional}. The purpose of this paper is to investigate the connection between ladder operators and conformal transformations in higher dimensions.

Love numbers are defined as constants of proportionality between the multipoles of an external tidal field and the induced tidal response in a compact object's mass density \cite{Binnington_2009}. Being formally located at infinity, the external tidal field grows as $r$ increases, whereas the perturbation to the gravitational potential which results from the induced mass density multipoles decays with growing $r$. This leads to the definition of relativistic Love numbers as a constant of proportionality between growing and decaying terms of a perturbed field decomposed into spherical harmonics at large $r$. As an illustrative example of how this plays out in general relativity consider the master equation for static field perturbations of a spin-$s$ field on a Schwarzschild background \cite{hideo,katagiri}:
\begin{align}
    \partial_r \big(f(r) \partial_r\Phi_\ell^{(s)}\big)-\bigg(\frac{\ell(\ell+1)}{r^2}-\frac{(s^2-1)r_s}{r^3}\bigg)\Phi_\ell^{(s)}=0,
    \label{eq: master eq}
\end{align}
where $\Phi^{(s)}_\ell$ is the radial master variable of some angular momentum quantum number, $\ell$, and as usual $f(r)=1-r_s/r$. For $s=2$ this reduces to the Regge-Wheeler equation and for $s=0$ it yields the equation of motion (EoM) of a static scalar, $\phi$, by virtue of the field redefinition $\Phi^{(s=0)}_\ell=r\phi_\ell$. To see how Love numbers are defined with relation to the solutions of these perturbation equations, consider the large $r$ limit, where we approximate  $r^2\partial_r(\partial_r\Phi_\ell^{(s)})-\ell(\ell+1)\Phi^{(s)}_\ell=0$ and find that a general solution is given by:
\begin{align}
    \Phi_\ell ^{(s)}\propto r\big(r^{\ell}+ k_\ell^{(s)}r^{-\ell-1}\big),
\end{align}
where $k_\ell^{(s)}$ are the Love numbers of a certain spin-$s$ field and some angular momentum quantum number, $\ell$.
There exist many different normalization conventions in the literature, but since we in this paper are only concerned with when Love numbers vanish or not, the above identification will suffice. Clearly, if a perturbed field on the spacetime background of some compact object has no branch decaying as $r^{-\ell-1}$, the corresponding Love number will exactly vanish. 

As seen above, Love numbers may be studied for different fields, the simplest case being that of the massless scalar field. In general, a large variety of Love numbers may be defined \cite{rodríguez2026lovenumbersblackholes}: dynamic and static, dissipative and conservative, linear and non-linear - all making up an independent degree of freedom in the 'space' of Love numbers. In this paper we will be concerned with static Love numbers of massless scalar fields on black hole backgrounds. The task of calculating Love numbers then amounts to solving the field equations on a curved background, expanding in spherical harmonics, and extracting the relative coefficients between the growing and decaying branches of solutions at large $r$. 

The aim of this paper is to show how ladder symmetries in higher dimensions arise from conformal transformations of the effective metric, generalizing the result in four spacetime dimensions from Refs. \cite{berens2025geometricsymmetriesvanishingblack,katagiri}. The novelty is in constraining the existence of ladder operators in higher dimensions, the method of tracing their action back to that of conformal Killing tensors (CKTs), and finally the decomposition of these in terms of conformal Killing vectors (CKVs), thus addressing the speculations in the discussion of Ref. \cite{berens2025geometricsymmetriesvanishingblack}.

The paper is structured as follows. In Sec. \ref{sec: Ladder operators} we first derive the ladder operators of a Schwarzschild black hole from conformal transformations of the effective metric. Following this, we recall the symmetry argument for the vanishing of black hole Love numbers based on the ladder operators, along with a generalization to higher dimensions. In Sec. \ref{sec: ckt reconstruction}, having shown the existence of ladder operators in higher dimensions, we reconstruct a CKT from these. It is then shown in an example how such a tensor decomposes into an outer product of CKVs. Finally in Sec. \ref{sec: conclusion} we discuss our findings and deliver our conclusion. 

Throughout the paper we use natural units in which $c=G=1$. The metric signature is predominantly positive. Since we will be concerned with static perturbations any time derivatives will be set to zero and the results will be given in terms of the number of spatial dimensions, $d=D-1$. As usual greek letters will denote spacetime indices and will be used to write general properties of e.g. conformal Killing tensors, while latin letters are used for purely spatial indices. 

\section{Ladder Operators}\label{sec: Ladder operators}
It has previously been shown in Refs. \cite{Hui_2022,berens2025geometricsymmetriesvanishingblack,katagiri} how ladder operators of a Schwarzschild black hole arise from CKVs and here we present a slightly different, yet equivalent, way of seeing this. Not only do we show how unit step ladder operators are sourced by CKVs in three dimensions, but we also show that such a relation does not exist in higher dimensions. This hints at the fact that ladder operators in higher dimensions do not shift $\ell$ by $\pm1$. Finally, we recall the argument for the vanishing of black hole Love numbers based on these operators.

\subsection*{Operator derivation}
As we are ultimately interested in how ladder operators are tied to CKVs in any number of spatial dimensions $d\geq3$, the derivation presented here will be as general as possible, only restricting to $d=3$ at the end. 

Consider the metric of a Schwarzschild-Tangherlini black hole in $d=D-1$ spatial dimensions,
\begin{align}
    ds^2 &= -fdt^2 + f^{-1}dr^2+r^2d\Omega^2_{d-1}, \ \\
    \nonumber f(r) &\equiv \bigg(1-\frac{r_{st}^{d-2}}{r^{d-2}}\bigg),\ d\geq 3,
\end{align}
where $d\Omega_{d-1}^2$ is the line element of a $d-1$ sphere and $r_{st}$ is the generalized Schwarzschild radius given by $r_{st}^{d-2} =16\pi M/((d-1)\Omega_{d-1})$. The dynamics of a static scalar field is derived from the minimally coupled action,
\begin{align}
    S= \frac{1}{2}\int d^dx\sqrt{g}\phi \Box \phi,
    \label{eq: min coup act}
\end{align}
where temporal derivatives have been set to zero. We would like to expand the field $\phi$ in spherical harmonics and for higher dimensions this requires the use of \textit{hyper} spherical harmonics:
\begin{align}
    \phi = \sum_{\ell,m,m_1,...}  \phi_\ell(r)\mathcal{Y}^{m,m_1,...}_\ell(\theta, \varphi,\psi,...)
    \label{eq: hypers}
\end{align}
where the ellipses denote additional quantum numbers, of which there are $d-1$ in total and $\ell\geq m\geq m_1 \geq...$ \cite{avery}. In hyper spherical harmonics the associated Legendre polynomials of ordinary spherical harmonics generalize to Gegenbauer polynomials, $C_\alpha^\beta$, which is made clear by virtue of the following relation \cite{avery}:
\begin{align}
    \mathcal{Y}_\ell^{m,m_1,...} = N_{\ell,m} \sin^m(\theta)C_{\ell-m}^{m+\frac{d-2}{2}}(\cos\theta)\cdot \mathcal{Y}_m^{m_1,...}.
    \label{eq: hyper rec rel}
\end{align}
For this derivation we will mostly be interested in $\ell$ which we denote as the principal (or angular momentum) quantum number. The eigenvalues of hyper spherical harmonics are $-\ell(\ell+d-2)$ when acting on them with the Laplacian of the $d-1$ sphere. This yields the following EoM:
\begin{align}
    \big[ r^{3-d}\partial_r(r^{d-1}f\partial_r)-\ell(\ell+d-2) \big]\phi_\ell=0
    \label{eq: eom}
\end{align}
This equation may also be obtained from a purely spatial \textit{effective} metric. Defining $ds^2=A(r)dr^2+B(r)d\Omega^2_{d-1}$ and solving for $A$ and $B$ to have the EoM yield Eq. (\ref{eq: eom}), one finds the effective metric to be:
\begin{align}
    ds^2 = f^{\frac{3-d}{d-2}}dr^2+r^2f^{\frac{1}{d-2}}d\Omega^2_{d-1}
    \label{eq: eff met}
\end{align}
This metric is conformally flat, which may be seen by transforming the radial coordinate as 
\begin{align}
    \nonumber \rho dr &= r\sqrt{f}d\rho \\
    \Rightarrow \rho & =\frac{r_{st}}{r}\big(1-\sqrt{f}\big)^\frac{-2}{d-2}
    \label{eq: rho def}
\end{align}
The transformed metric becomes
\begin{align}
    ds^2=\frac{r^2f^{\frac{1}{d-2}}}{\rho^2}\big( d\rho^2+\rho^2d\Omega^2_{d-1}\big).
\end{align}
Being conformally flat, the group of conformal isometries of this metric, \textit{ie.} flows which rescale the metric, consist of the well-known translations, rotations, dilation and special conformal transformations (SCTs):
\begin{align}
    \nonumber P_i &= \partial_i,\ &(\text{Translation})\\
    \nonumber J_{ij}&=x_i\partial_j-x_j\partial_i, &(\text{Rotations})\\
    \nonumber D&=x^i\partial_i, & (\text{Dilation})\\
    K_i &= 2x_i(x^j\partial_j)-(x^j x_j)\partial_i, &(\text{SCT})
    \label{eq: CT}
\end{align}
Note that the indices here are not to be understood as tensor indices, but rather as labels. In the language of differential geometry these generators correspond to CKVs, $\xi^\mu$, which are defined through the Lie derivative of the metric:
\begin{align}
    \mathcal{L}_\xi g_{\mu\nu} = 2\nabla_{(\mu}\xi_{\nu)} = \lambda(x)g_{\mu\nu} = \frac{2}{d}\nabla_\alpha \xi^\alpha g_{\mu\nu},
    \label{eq: CKV eq}
\end{align}
that is, they are vectors whose flow preserves the metric up to some rescaling by a function $\lambda(x)$. A CKV which fulfills the following condition is further denoted as a \textit{melodic} CKV as defined in Ref. \cite{berens2025geometricsymmetriesvanishingblack}:
\begin{align}
    \Box (\nabla \cdot \xi) = 0.
    \label{eq: melodic ckv}
\end{align}
In Ref. \cite{Berens_2023,berens2025geometricsymmetriesvanishingblack} it is shown that melodic CKVs give rise to symmetries of the action, where the variation sourced by the CKV of the scalar field is:
\begin{align}
    \delta_\xi \phi = \xi^\mu \partial_\mu \phi + \frac{d-2}{2d}\big(\nabla \cdot\xi\big)\phi.
    \label{eq: CKV act on sc}
\end{align}
This variation can be derived from considering $\xi^\mu$ as a Killing vector of some suitably Weyl-transformed metric, $\tilde g_{\mu\nu} = \Omega^2 g_{\mu\nu}$, on which the natural action of $\xi^\mu$ on $\tilde \phi = \Omega^{(2-d)/2}\phi$ is simply that of a Lie derivative: $\delta \tilde \phi = \mathcal{L}_\xi \tilde \phi = \Omega^{(2-d)/2}\delta \phi$. It can be shown that for a CKV to generate a first order symmetry of the EoM it must be melodic. That is, $[\Box,\delta_\xi]\phi$ will vanish (assuming that $\phi$ solves the EoM) if, and only if, $\Box\nabla\cdot\xi=0$. Thus, melodicity is a sufficient and necessary condition for a CKV to generate a symmetry of the EoM. 

Among the generators in Eq. (\ref{eq: CT}) two are of special interest to us: translations and SCTs in the $z$-direction, as these only have $r$- and $\theta$-components and thereby mix different $\ell$'s when expanded in hyper spherical harmonics. When written in spherical coordinates these generators read:
\begin{align}
    \nonumber P_z &= \xi^i_{(P)}\partial_i, &  \tilde\xi^i_{(P)} &= \{\cos\theta,-\rho^{-1}\sin\theta,0,...\} \\
    &&\xi^i_{(P)}&= \frac{1}{\rho}\{r\sqrt{f}\cos\theta,-\sin\theta,0,...\}
    \label{eq: pz}\\
    \nonumber K_z &= \xi^i_{(K)}\partial_i, & \tilde    \xi^i_{(K)} &= \{ \rho^2\cos\theta,\rho\sin\theta,0,... \}\\
    &&\xi^i_{(K)} &=\rho\{r\sqrt{f}\cos\theta,\sin\theta,0,...\}
    \label{eq: Kz}
\end{align}
where the vectors without tildes refer to the original coordinates of Eq. (\ref{eq: eff met}) and the ellipses signify that the rest of the vector components all vanish. These CKVs are both of the form below and their natural action on a scalar field on the effective metric becomes:
\begin{align}
    \xi^i&=\{a(r)\cos\theta,b(r)\sin\theta,...\} \Rightarrow\label{eq: ladder vec} \\
    \delta_\xi &= x\big(a(r)\partial_r +c(r)\big) - \big(1-x^2\big)b(r) \partial_x,
\end{align}
where we write  $c(r)x =\frac{d-2}{2d}\nabla\cdot\xi$, and define $x\equiv \cos\theta$. When inserting this into a hyper spherical expansion of $\phi$ and using the identities of Gegenbauer polynomials listed in Appendix \ref{app: rec rel} one finds that:
\begin{align}
    \nonumber \delta_X \big(\mathcal{Y}_\ell^{m,...}\phi_\ell\big) = &\bigg(n_+\Big[a\partial_r+c+b\ell \Big]\mathcal{Y}_{\ell+1}^{m,...} \\
    \nonumber &+n_-\Big[a\partial_r + c - b(\ell+d-2)\Big]\mathcal{Y}_{\ell-1}^{m,...}\bigg)\phi_\ell\\
    = & n_+\mathcal{O}_\ell^+\phi_\ell\mathcal{Y}_{\ell+1}^{m,...} + n_-\mathcal{O}_\ell^-\phi_\ell \mathcal{Y}_{\ell-1}^{m,...},
    \label{eq: deltaX}
\end{align}
where $n_\pm$ are some normalizations dependent on $\ell$ and $m$ \cite{Hui_2022}. If the operators $\mathcal{O}^\pm_\ell$ furnish a symmetry of the EoM, we denote them as unit step ladder operators, $D_\ell^\pm$, since they carry a solution from one $\ell$ to a solution of a principal quantum number exactly one higher or lower (contrary to arbitrary ladder operators which may shift $\ell$ by any integer). Operators arising from melodic CKVs with the angular dependence of Eq. (\ref{eq: pz}) and (\ref{eq: Kz}) will therefore be unit step ladder operators. 

We would like to investigate how the existence of such ladder operators depends on the spatial dimension, $d$. For this purpose, we first consider the constraints on $A(r)\equiv a(r)/f(r)$ and $b(r)$ from the conformal Killing equation, Eq. (\ref{eq: CKV eq}). The diagonal and off-diagonal terms impose the respective constraints:
\begin{align}
    \nonumber 2\nabla_{(r}\xi_{r)}&=\frac{2}{d}\nabla\cdot \xi \ g_{rr} &\Rightarrow&\  b=fA'+\frac{A}{2r}\big(d-2-df\big),\\  
    \nonumber 2\nabla_{(r}\xi_{\theta)}&=0 &\Rightarrow&\  b'=\frac{A}{r^2} ,
\end{align}
where primes denote differentiation wrt. $r$. Combining these two differential equations we obtain a second order ODE of $A(r)$:
\begin{align}
     2fA''&=\frac{A}{r^2}d(d-1)(1-f)-\frac{A'}{r}\big(3d-6-(3d-4)f\big).
     \label{eq: A diff}
\end{align}
Solutions to this equation then yield functions $A(r)$, and thereby $b(r)$, which ensure that the vector in Eq. (\ref{eq: ladder vec}) is a CKV. Luckily, we need not solve this differential equation, as we already know of two linearly independent solutions, namely those given by Eqs. (\ref{eq: pz}) and (\ref{eq: Kz}) which together span the space of solutions. The intersection between this solution space and that of the melodic condition is then what is needed to find unit step ladder operators. To that end we first write the divergence of $\xi^i$ expressed in terms of $A(r)$:
\begin{align}
    \nabla\cdot\xi = d\cos\theta \bigg( A'f+A\frac{(d-1)}{2r}(1-f) \bigg)
\end{align}
It is then incredible to see that the melodic condition reduces to the following simple relation:
\begin{align}
    \nonumber  0&=\Box (\nabla\cdot\xi)\Rightarrow\\
    \nonumber 0&= \Bigg[r^{3-d}\partial_r\big(r^{d-1}f\partial_r\big)-\frac{\partial_\theta\big(\sin^{d-2}(\theta)\partial_\theta\big)}{\sin^{d-2}(\theta)}\Bigg]\nabla\cdot\xi ,\\
    &\Rightarrow rA'-(d-1)A=0,
\end{align}
where we employ the ODE above to significantly simplify the expression. 
This differential equation is easily solved and we see that $A(r)\propto r^{d-1}\Rightarrow a(r)\propto r^{d-1}f(r)$. What we have found then is a necessary condition on $a(r)$ for Eq. (\ref{eq: ladder vec}) to be a melodic CKV, though it is not sufficient. Inserting this as an ansatz into Eq. (\ref{eq: A diff}) gives the additional constraint on sufficiency:
\begin{align}
    (d-3)(d-1)r^{d-3}=0,
\end{align}
In conclusion, only in $d=3$ dimensions can we find unit step ladder operators sourced by a CKV. The $d=1$ solution is trivial and of no interest since the metric is only defined for $d\geq3$. This is a necessary and sufficient condition for the existence of unit step ladder operators sourced by a CKV. However, we can not exclude their existence from other origins, such as higher rank tensors, nor the existence of ladder operators which do not operate in steps of $\pm1$, as we will see later on. 

Back in $d=3$ we find that the melodic CKV can be written in terms of the vectors in Eqs. (\ref{eq: Kz}), (\ref{eq: pz}) as:
\begin{align}
    \xi^i = \xi^i_{(K)}-\xi^i_{(P)}= \{ 4r_{s}^{-1}\Delta \cos\theta,2r_{s}^{-1}\Delta'\sin\theta,0 \},
    \label{eq: ckv 3d}
\end{align}
where we define $\Delta \equiv r^2f$ which indeed satisfies $a(r)\propto r^2f$. The ladder operators are then defined as:
\begin{align}
    D^+_\ell &\equiv -r_s^{-1}\bigg(\Delta \partial_r +\Delta'\frac{\ell+1}{2}\bigg),\\
    D^-_\ell &\equiv r_s^{-1}\bigg(\Delta\partial_r -\Delta' \frac{\ell}{2}\bigg),
    \label{eq: ladder 3d}
\end{align}
up to some normalization. It has now been shown how these arise from translations and SCTs of the effective metric. Contrary to other places in the literature \cite{Hui_2022,berens2025geometricsymmetriesvanishingblack,katagiri}, the above definition of the ladder operators is dimensionless due to the factor $r_{st}^{-1}$. We find this normalization to be advantageous as it allows a more natural generalization to higher dimensions.

Previous investigations \cite{berens2025geometricsymmetriesvanishingblack,katagiri,Hui_2022} have derived the ladder operators from a boost-isometry of a hyperbolic space derived from a Weyl-transformed effective metric - essentially identifying $\xi^i$ in Eq. (\ref{eq: ckv 3d}) with a boost. The obtained CKV is the same, however the decomposition into $\xi^i_{(K)}$ and $\xi^i_{(P)}$ presented here will be seen to reveal an interesting pattern in higher dimensions.

\subsection*{Vanishing of Love numbers from ladder operators}
For completeness, we summarize the symmetry argument utilizing these operators to show the vanishing of black hole Love numbers. More details can be found in Ref. \cite{Hui_2022} or \cite{katagiri}. Throughout this subsection we only consider the case of $d=3$.

As is shown in the above derivation, ladder operators serve to raise or lower the principal quantum number $\ell$ of a radial solution. This is seen more explicitly by defining a Hamiltonian of our problem as $H_\ell \equiv -\Delta r_s^{-2}\big( \partial_r (\Delta\partial_r)-\ell(\ell+1)\big)$, \textit{ie.} $-\Delta r_s^{-2}$ times the EoM, and considering the following intertwining relation:
\begin{align}
    H_{\ell\pm1}D^\pm_\ell=D_\ell^\pm H_\ell.
    \label{eq: intertwine}
\end{align}
This shows that if a field, $\phi_\ell$, solves the EoM for $\ell$, then the field $D^\pm_\ell\phi_\ell$ will solve the EoM corresponding to $\ell\pm1$. The following 'factorization' and 'commutation' relations between ladder operators and the Hamiltonian can also be shown \cite{Hui_2022}:
\begin{align}
    D^-_{\ell+1}D^+_\ell &= H_\ell + \frac{(\ell+1)^2}{4},
    \label{eq: SUSY fac 3d} \\
    D^-_\ell D^+_{\ell-1} & =D^+_{\ell-2}D^-_{\ell-1} + \frac{(2\ell-1)}{4}
    \label{eq: com 3d}
\end{align}
Note the similarity between Eq. (\ref{eq: SUSY fac 3d}) and the factorization of supersymmetric quantum mechanics. This similarity arises from the fact that both the transformations of SUSY QM and the ladder operators above can be seen to originate from the more general mathematical theory of Darboux transformations \cite{deluca2026hiddensymmetriestidallove}. 

To show how the vanishing of Love numbers is enforced by the ladder operators, one identifies a conserved charge:
\begin{align}
    \nonumber P_0&\equiv \Delta \partial_r \phi_0, &\partial_rP_0=0\\
    P_\ell& \equiv\Delta\partial_r(D_1^-D_2^-...D^-_\ell\phi_\ell),& \partial_r P_\ell = 0,
\end{align}
where the lowering operators have been used to tie any solution $\phi_\ell$ to the $\ell=0$ solution and thus establishing the conservation of $P_\ell$ wrt. $r$. This highlights the importance of unit step ladder operators contrary to ladder operators of arbitrary step size, as we will see later. It is interesting to note that $P_\ell$ may be derived from an equivalent supersymmetric action of the partners $\phi_\ell$ and $\phi_{\ell+1}$ which is invariant under $\delta \phi_\ell = D^-_{\ell+1} \phi_{\ell+1}$ and $\delta \phi_{\ell+1} = D^+_\ell \phi_\ell $ \cite{katagiri}. 

We now consider the asymptotic solutions of the EoM when $r\gg r_s$ and when $r\sim r_s$. For large $r$ the EoM approximates to $[\partial_r(r^2\partial_r)-\ell(\ell+1)]\phi_\ell=0$ and it is seen that $\phi_\ell\sim r^\ell$ and $\phi_\ell\sim r^{-\ell-1}$ make up the valid solutions as explained in the Introduction. It may be shown that $D_\ell^- r^{-\ell-1}\propto r^{-\ell}+ \mathcal{O}(r^{-\ell-1})$ and thus the lowering operators raise the power of $r$ in $\phi_\ell\sim r^{-\ell-1}$ by 1 to leading order. Applying $\ell$ such operators, as in $P_\ell$, will result in something that goes as $r^{-1}$ and therefore $P_\ell\neq0$ for the decaying branch of solutions. On the contrary, any polynomial solution of the EoM may be built from applying $D^+_\ell D^+_{\ell-1}...D^+_0$ to a constant $\phi_0$ and by using the 'commutation' relations of Eq. (\ref{eq: com 3d}) it can be shown that $P_\ell=0$ for the branch of growing solutions.

Considering now the limit $r\sim r_s$ we expand the EoM in terms of the variable $\epsilon \equiv r-r_s$ which leads to $[r_{s}\partial_\epsilon(\epsilon\partial_\epsilon)-\ell(\ell+1)]\phi_\ell=0$. One ansatz could be to write a solution as $\phi_\ell \sim \epsilon^x + \mathcal{O}(\epsilon^{x+1})$ for some exponent $x$. The EoM then constrains that $x=0$ to leading order. The corresponding value of $P_\ell$ subsequently vanishes. Another ansatz could be to write $\phi_\ell\sim \ln(\epsilon/r_s) + \mathcal{O}(\epsilon\ln(\epsilon/r_s))$ which has $P_\ell\neq 0$ to leading order. However, a problem with such a solution is that $\ln(\epsilon/r_s)=\ln((r-r_s)/r_s)$ blows up at the horizon. The unphysical behaviour of these solutions therefore forces us to discard them. 

A priori there should be no connection between solutions at different asymptotes. The beauty of the ladder operators and the conserved charge $P_\ell$ is exactly to establish such a connection. Since $P_\ell$ is constant across $r$, the decaying solutions at large $r$ which have a non-zero $P_\ell$ must therefore contain elements of the logarithmic solution near the horizon. To avoid unphysical solutions, the decaying branch of solutions are therefore discarded which ultimately forces the Love numbers to vanish. 

Similar arguments may be carried out for fields of higher spin and ladder operators have been found for the Teukolsky, Regge-Wheeler and Zerilli equations \cite{berens2025geometricsymmetriesvanishingblack,Hui_2022,katagiri}. Likewise, equivalent relations between conformal transformations of the effective metric and ladder operators may be found in $d=3$ for all these cases \cite{berens2025geometricsymmetriesvanishingblack}.

\subsection*{Ladders in higher dimensions}
In light of the above, it might seem surprising that ladder operators can also be found for higher dimensional black holes. By means of a suitable coordinate transformation Eq. (\ref{eq: eom}) may be recast into the shape
\begin{align}
    \partial_y (\Delta_y \partial_y \phi_{\hat\ell} ) -\hat{\ell}(\hat{\ell}+1)\phi_{\hat\ell} = 0,\ \  y \equiv \bigg(\frac{r}{r_{st}}\bigg)^{d-2},
    \label{eq: y eom}
\end{align}
where $\Delta_y \equiv y(y-1)$ and $\hat{\ell}\equiv \ell/(d-2)$ is the re-scaled principal quantum number. Comparing this to Eq. (\ref{eq: eom}) with $d=3$ we see a striking resemblance. By transforming into the $y$-coordinate we may define ladder operators for any number of dimensions:
\begin{align}
    \nonumber  D^+_{\hat{\ell}} &= -\Delta_y \partial_y -\Delta_y'\frac{\hat{\ell}+1}{2},\\
     D^-_{\hat{\ell}} &= \Delta_y \partial_y -\Delta_y'\frac{\hat{\ell}}{2}
     \label{eq: y ladder}
\end{align}
However, this comes at a cost. Though the operators shift $\hat{\ell}$ in unit steps, it is only when $\hat{\ell}$ is an integer that the corresponding solution to the EoM may be brought back to $\phi_0$. The consequence being that the conserved charge $P_{\hat{\ell}}$ is only defined for integer $\hat \ell$. Therefore, static Love numbers only vanish for $\hat\ell \in \mathbb{N}$, a result which has been verified by other means elsewhere \cite{Kol_2012}. 

We will find it advantageous to take a look at the operators in Eq. (\ref{eq: y ladder}) in the original $r$ coordinate, in which case they read:
\begin{align}
    \nonumber D^+_\ell &= \frac{1}{d-2}\bigg[ -\frac{r^{d-1}}{r_{st}^{d-2}}f\partial_r - \frac{r^{d-2}}{r_{st}^{d-2}}\big(1+f\big)\frac{\ell+d-2}{2}  \bigg]\\
     D^-_\ell &= \frac{1}{d-2}\bigg[ \frac{r^{d-1}}{r_{st}^{d-2}}f\partial_r - \frac{r^{d-2}}{r_{st}^{d-2}}\big(1+f\big)\frac{\ell}{2}  \bigg],
    \label{eq: ladder d dim}
\end{align}
which do indeed reduce to the correct operators in $d=3$.
The factorization, 'commutation' and intertwining relation we found for $d=3$ then take the form:
\begin{align}
    \nonumber D^-_{\ell+d-2}D^+_\ell &=(d-2)^{-2} H_\ell+\frac{(\ell+d-2)^2}{4(d-2)^2},\\
    \nonumber D^-_\ell D^+_{\ell-(d-2)}&= D^+_{\ell-2(d-2)} D^-_{\ell-(d-2)}+\frac{2\ell-(d-2)}{4(d-2)},\\
    H_{\ell+d-2}D^+_{\ell}&=D^+_\ell H_\ell,
\end{align}
where the higher dimensional Hamiltonian is defined as $H_\ell \equiv- (r/r_s)^{2d-4}f\big( r^{3-d}\partial_r (r^{d-1}f\partial_r)-\ell(\ell+d-2) \big)$. Importantly, these algebraic relations reduce correctly to those in Eqs. (\ref{eq: intertwine}), (\ref{eq: SUSY fac 3d}), and (\ref{eq: com 3d}). 
Note that the final equation shows that now that $\ell$ is once again an integer, the operators no longer shift $\ell$ by one, but instead by $d-2$: they are \emph{not} unit step ladder operators and this result therefore does not contradict the previous section. Deriving the expression of the ladder operators and their algebra in the $r$ coordinate gives us this important insight, which will be crucial for seeing how they are sourced by the action of higher rank CKTs. Regarding the vanishing of Love numbers in higher dimensions, the same conclusion holds, \textit{ie.} they vanish for $\ell = n\cdot(d-2), \ n\in\mathbb{N}$.

\section{Reconstructing conformal Killing tensors from ladder operators }\label{sec: ckt reconstruction}
In this section we reverse the derivation of the ladder operators in $d=3$, drawing on the lessons taught in the previous sections. The strategy will be to take the ladder operators of Eq. (\ref{eq: ladder d dim}) and nestle them back into a hyper spherical expansion of the field and match the outcome to the action of a CKT.
In $d$ dimensions the ladder operators work in steps of $d-2$ and we would therefore like to relate the hyper spherical harmonic $\mathcal{Y}_{\ell\pm (d-2)}^{m,...}$ to $\mathcal{Y}_\ell^{m,...}$, thus relating $C_{\ell-m\pm(d-2)}^{m+(d-2)/2}$ to $C_{\ell-m}^{m+(d-2)/2}$. By means of certain properties of Gegenbauer polynomials (see Appendix \ref{app: rec rel}), we find the following recursion relations:
\begin{widetext}
\begin{align}
        \sin^m(\theta)C_{\ell-m+(d-2)}^{m+\frac{d-2}{2}} &= \prod_{s=\ell}^{\ell+(d-3)} \Bigg[\frac{\mathcal{A}^+_s}{(s-m+1)}\Bigg] \sin^m(\theta)C_{\ell-m}^{m+\frac{d-2}{2}} \equiv \mathcal{X}_{\ell+d-2}^+ \sin^m(\theta)C_{\ell-m}^{m+\frac{d-2}{2}},\label{eq: grand rec +} \\
    \nonumber \\
    \nonumber \mathcal{A}^+_s &\equiv (s+d-2)\cos\theta +\sin\theta\partial_\theta,
\end{align}
\begin{align}
    \sin^m(\theta)C_{\ell-m-(d-2)}^{m+\frac{d-2}{2}} &= \prod_{s=\ell}^{\ell-(d-3)} \Bigg[\frac{\mathcal{A}^-_s}{(s+m+d-3)}\Bigg] \sin^m(\theta)C_{\ell-m}^{m+\frac{d-2}{2}} \equiv \mathcal{X}_{\ell-d+2}^- \sin^m(\theta)C_{\ell-m}^{m+\frac{d-2}{2}},
    \label{eq: grand rec -}\\
    \nonumber \\
    \nonumber \mathcal{A}^-_s&\equiv s\cos\theta -\sin\theta\partial_\theta,
\end{align}
\end{widetext}
where the operator products are to be ordered from the left, \textit{ie.} $\mathcal{A}_{\ell-(d-3)}^-\mathcal{A}_{\ell-d+2}^-...\mathcal{A}^-_{\ell-1}\mathcal{A}_\ell^-$.
Notice the non-trivial multiplication of $\sin^m(\theta)$ onto the Gegenbauer polynomial. The variation $\delta\phi$ which sources the ladder operators is then written as:
\begin{align}
    \delta \phi = \sum_{\ell,m,...} \big[ n_+\mathcal{X}_{\ell+d-2}^+D^+_\ell + n_-\mathcal{X}^-_{\ell-d+2}D^-_\ell \big] \phi_\ell \mathcal{Y}_\ell^{m,...},
    \label{eq: del phi d}
\end{align}
where we have allowed independent normalizations, $n_\pm$, for the 'plus' and 'minus' terms as in Eq. (\ref{eq: deltaX}). The task is then to write $n_+\mathcal{X}_{\ell+d-2}^+D^+_\ell + n_-\mathcal{X}^-_{\ell-d+2}D^-_\ell$ independently of $\ell$'s and $m$'s (except for an overall factor) such that the action of the CKT may be stated purely as a differential operator. 

In the beginning of this section we stated that we will be matching the ladder operators to a CKT, not a CKV. The necessity of this is manifest from the recursion relations above when compared to the action of a CKV on a scalar field. In $d$ dimensions derivatives of order $d-2$ will occur in Eqs. (\ref{eq: grand rec +}), (\ref{eq: grand rec -}). Meanwhile, Eq. (\ref{eq: CKV act on sc}) only has derivatives of order unity. This then demands tensors of higher rank to source the ladder operators. In light of the paper on higher order symmetries of the Laplacian by Eastwood \cite{eastwood2002highersymmetriesLaplacian}, it is also natural to expect a CKT of rank $d-2$ emerging from a symmetry of degree up to $d-2$ in derivatives. One might object that since there are derivatives of order $d-2$ in $\mathcal{X}^\pm_{\ell\pm(d-2)}$ and of order unity in $D_\ell^\pm$ the highest order of derivatives will be $d-1$ which cannot be sourced by a rank $d-2$ CKT. However, the freedom of choosing the normalizations $n_\pm$ allows us to cancel the single derivative of order $d-1$ from $\mathcal{X}^+_{\ell+(d-2)}D_\ell^+$ with the one from $\mathcal{X}^-_{\ell-(d-2)}D_\ell^-$. 

\subsection*{Example: $d=4$}
The expressions resulting from Eq. (\ref{eq: del phi d}) quickly becomes daunting and cumbersome to work with as $d$ grows. To illustrate the method of reconstructing CKTs from the ladder operators we now look closer at $d=4$. In this case, much work has already been done on general symmetries generated by CKTs  \cite{berens2025geometricsymmetriesvanishingblack, Rani_2003}. Specifically it is shown in Ref. \cite{berens2025geometricsymmetriesvanishingblack} that a rank 2 CKT, $K^{\mu\nu}$, gives rise to a symmetry of the EoM (or Laplacian rather) if it fulfills the following melodic \textit{tensor} condition:
\begin{align}
    2R\nabla_\mu K^{\mu\nu}+(d+2)K^{\mu\nu}\nabla_\mu R + R\nabla^\nu K^\mu_\mu =0,
    \label{eq: melodic ckt}
\end{align}
where $R$ is the Ricci scalar. The operators which enact this symmetry are given by:
\begin{widetext}
\begin{align}
            \nonumber \delta_K \phi = \bigg[&K^{\mu\nu}\nabla_\mu\nabla_\nu + \frac{d}{d+2}(\nabla_\mu K^{\mu\nu})\nabla_\nu+\frac{d(d-2)}{4(d+1)(d+2)}(\nabla_\mu\nabla_\nu K^{\mu\nu}) - \frac{d+2}{4(d+1)}R_{\mu\nu}K^{\mu\nu}\\
     &-\frac{d-2}{4(d+1)(d+2)}\Box K^\mu_\mu -\frac{1}{d+2}\nabla_\nu K^\mu_\mu\nabla^\nu   +\frac{1}{2(d-1)(d+1)}RK^\mu_\mu\bigg]\phi,\label{eq: ckt sym}\\ 
     \nonumber \\
    \nonumber \Bar{\delta}_K \phi = \bigg[&K^{\mu\nu}\nabla_\mu\nabla_\nu + \frac{d+4}{d+2}(\nabla_\mu K^{\mu\nu})\nabla_\nu+\frac{d+4}{4(d+1)}(\nabla_\mu\nabla_\nu K^{\mu\nu}) - \frac{d+2}{4(d+1)}R_{\mu\nu}K^{\mu\nu}\\
     &+\frac{3}{4(d+1)}\Box K^\mu_\mu +\frac{1}{d+2}\nabla_\nu K^\mu_\mu\nabla^\nu +\frac{1}{2(d-1)(d+1)}RK^\mu_\mu\bigg]\phi,
    \label{eq: ckt sym bar}
\end{align}
\end{widetext}
such that $\Box \delta_K\phi = \Bar{\delta}_K\Box\phi$, \textit{ie.} if $\phi$ is a solution of the EoM, then so is $\delta_K\phi$, hence $\delta_K$ maps solutions to other solutions as $\delta_\xi$ did for melodic CKVs. This definition of a symmetry of the Laplacian is aligned with that given in the work of Eastwood \cite{eastwood2002highersymmetriesLaplacian}. Others denote this sort of symmetry an intertwining relation. Importantly from Eq. (\ref{eq: ckt sym}) it is seen that when matching $\delta\phi$ to $\delta_K\phi$ the coefficients of any 2nd order derivatives will give the non-vanishing elements of the sought-after CKT - a statement which may be generalized to symmetries of higher rank \cite{eastwood2002highersymmetriesLaplacian}. Evaluating Eq. (\ref{eq: del phi d}) at $d=4$, constraining $n_+$ such that the 3rd order derivatives cancel and reducing the expression gives:
\begin{widetext}
\begin{align}
    \nonumber \delta \phi & =\sum_{\ell,m...}\frac{n_-(\ell+1)}{2(\ell+m+1)(\ell+m)}\Bigg[ -2\frac{r^3}{r_{st}^2}f(r) \big(1+2\cos(2\theta)+\sin(2\theta)\partial_\theta\big)\partial_r -\frac{r^2}{r_{st}^2}(f(r)+1)\\ 
    & \times \big(\cos^2(\theta)(4+\ell(\ell+2))+2\cos(2\theta)+3\sin(2\theta)\partial_\theta 
    + \sin^2\theta\partial_\theta^2  \big) \Bigg]\phi_\ell C_{\ell-m}^{m+1}(\cos\theta)\, \sin^m(\theta) Y_m^{m_0}(\varphi,\psi)
    \label{eq: del phi 4d}
\end{align}
A single term of $\ell(\ell+2)$ remains inside the square brackets, but this may be replaced by either the radial EoM ($\Box_r= r^{-1}\partial_r(r^3f(r)\partial_r)$) or the Laplacian on the 3-sphere ($\nabla_{S^3}$), of which the radial solutions and the hyperspherical harmonics are eigenfunctions with eigenvalue $\pm\ell(\ell+2)$ respectively. In general one could write:
\begin{align}
    \ell(\ell+2) \phi_\ell \mathcal{Y}_\ell^{m,m_1...} =  \Big[\big(1-\alpha(x)\big)\Box_r-\alpha(x)\nabla_{S^3}\Big]\phi_\ell\mathcal{Y}_\ell^{m,m_1...},
\end{align}
where $\alpha(x)$ is any coordinate-dependent function. This highlights the fact that from a CKT, $K^{\mu\nu}$, a 'class' of CKTs may be obtained simply by adding a term $h_{(\alpha)} (x)g^{\mu\nu}$, where in our case $h_{(\alpha)}(x) = \alpha(x)r^4r_{st}^{-2}\sqrt{f}(1+f)\cos^2(\theta)$. Identifying the non-vanishing elements of a CKT by the coefficients of 2nd order derivatives in Eq. (\ref{eq: del phi 4d}) we find that
\begin{align}
    K^{ij}\sim\frac{r^2}{r_{st}^2}\big(f+1\big)
    \begin{pmatrix}
        (\alpha-1)r^2f\cos^2(\theta) & \frac{-rf}{1+f}\sin(2\theta) &0&0\\
        \frac{-rf}{1+f}\sin(2\theta) & \alpha\cos^2(\theta)-\sin^2(\theta) &0 &0\\
        0& 0& \alpha \cot^2(\theta) &0\\
        0&0&0& \alpha \frac{\cot^2(\theta)}{\sin^2(\varphi)}
    \end{pmatrix},
    \label{eq: CKT}
\end{align}
\end{widetext}
up to some normalization and where the matrix indices are ordered as $i,j = \{r,\theta,\varphi,\psi\}$. This is indeed a conformal Killing tensor of the effective metric (Eq. (\ref{eq: eff met}) with $d=4$), which can be checked by inserting it into the conformal Killing tensor equation:
\begin{align}
    \nabla_{(\mu}K_{N)} = Q_{(N-1}g_{\nu_n\mu)},
\end{align}
where $N$ is a symmetric multi-index such that $K_N = K_{\nu_1\nu_2...\nu_n}$ and $Q_{N-1}$ is some tensor of rank one less than $K$. 
At this point it could be interesting to double check if Eq. (\ref{eq: del phi 4d}) really does arise from $K^{ij}$ inserted into Eq. (\ref{eq: ckt sym}). It can be shown that the terms of first order in derivatives exactly matches between the two expressions independently of $\alpha$. However, looking at the terms of order 0 in derivatives,
\begin{align}
    \nonumber \delta\phi\bigg|_{\partial^0} =& -\frac{r^2}{r_{st}^2}\big(f(r)+1\big)\big(8\cos^2(\theta)-2\big)\phi,\\
    \nonumber \delta_K\phi\bigg|_{\partial^0} =& \bigg[\frac{1}{15}\nabla_i\nabla_j K^{ij}-\frac{3}{10}R_{ij}K^{ij} \\&- \frac{1}{60}\Box K^i_i + \frac{1}{30}RK^i_i\bigg]\phi,
\end{align}
these are only found to be equal if $\alpha=1$. Where does this constraint on $\alpha(x)$ come from? The answer is that it arises from the melodic condition, Eq. (\ref{eq: melodic ckt}). A whole class of CKTs is defined in Eq. (\ref{eq: CKT}), each with their own expression for $\alpha(x)$, but only a specific subset of them will be melodic. Inserting $K^{ij}$ into Eq. (\ref{eq: melodic ckt}) and solving for $\alpha(x)$ gives two differential equations in $\alpha(x)$ which are simultaneously solved by:
\begin{align}
    \alpha(x)&=1+\frac{kf}{(1-f^2)\cos^2\theta},\label{eq: alpha}\\
    \nonumber \Rightarrow h_{(\alpha)}&=\frac{r^4}{r_{st}^2}\sqrt{f}(1+f)\cos^2\theta+\frac{3k}{2R},
\end{align}
where $k$ is some constant and $R$ is the Ricci scalar, $R=\frac{3r_{st}^4}{2r^6f^{3/2}}$. Upon inserting $R^{-1}g^{ij}$ into the operator in Eq. (\ref{eq: ckt sym}) we find that $\delta_K=R^{-1}\Box-\frac{1}{6}$ which is a trivial on-shell symmetry of the Laplacian. Therefore, no matter what constant we choose for $k$ we would still get the same ladder operators out in the end. 
For an arbitrary $\alpha(x)$, the operators in Eqs. (\ref{eq: ckt sym}) and (\ref{eq: ckt sym bar}) define a symmetry of the \textit{conformal} Laplacian, $\Box_c \equiv \Box -(d-2)R/(4d-4)$ \cite{berens2025geometricsymmetriesvanishingblack}. This offers a nice consistency check, as the ladder operators are seen to be symmetries of the actual Laplacian and not just its conformal variant. 

Killing tensors, as well as CKTs, may be either reducible or irreducible. Reducible Killing tensors consist of a sum of symmetric outer products of lower rank Killing tensors, often just Killing vectors. The symmetries generated by these are trivial in the sense that they may be derived from the symmetries of their constituents - if $A$ and $B$ are conserved then so is $A\cdot B$. On the other hand, irreducible Killing tensors may not be written as a combination of lower rank tensors, and their associated symmetries are non-trivial and are often denoted as hidden symmetries \cite{Rani_2003,eastwood2002highersymmetriesLaplacian}. Is the tensor in Eq. (\ref{eq: CKT}) reducible? May it be expressed in terms of the CKVs which sourced the ladder operators in $d=3$? To both questions the answer is affirmative. The tensor allows a decomposition as:
\begin{align}
    K^{ij} = \frac{-1}{2}\big( \xi_{(P)}^i  \xi_{(P)}^j+  \xi_{(K)}^i  \xi_{(K)}^j \big)+h_{(\alpha)}g^{ij} ,
    \label{eq: red ckt}
\end{align}
where the explicit expressions for $\xi_{(P)}^i$ and $\xi_{(K)}^j$ can be derived from Eqs. (\ref{eq: pz}), (\ref{eq: Kz}) using Eq. (\ref{eq: rho def}) evaluated at $d=4$. From this class of CKTs a subset of them defined by their value of $\alpha(x)$ in Eq. (\ref{eq: alpha}) were seen to be melodic and it is from these that the ladder operators arise. Thus we have showed that the geometric origin of the ladder operators in $d=4$ come from the same conformal transformations as in $d=3$. 

\subsection*{Extrapolating to higher $d$}
It has previously been shown that symmetries of the Laplacian on a conformally flat metric are in general generated by conformal Killing tensors \cite{eastwood2002highersymmetriesLaplacian}. The symmetry operators, along with the melodic condition, given in Eqs. (\ref{eq: melodic ckt}), (\ref{eq: ckt sym}), and (\ref{eq: ckt sym bar}) are examples of this for rank 2 tensors. Guessing that the ladder operators in $d$ dimensions are generated by higher rank conformal Killing tensors is therefore natural. Though the melodic conditions of CKVs and CKTs as defined in Eqs. (\ref{eq: melodic ckt}), (\ref{eq: melodic ckv}) have not been generalized to higher rank tensors, we know from Eastwood that such conditions must exist \cite{eastwood2002highersymmetriesLaplacian}.

As a way of extrapolating the pattern seen from Eqs. (\ref{eq: ckv 3d}), (\ref{eq: red ckt}), we briefly investigate the case of $d=5$. Evaluating Eq. (\ref{eq: del phi d}) at $d=5$ gives the following terms of third order in derivatives (for the full expression see Appendix \ref{App: 5d}):

\begin{align}
    \nonumber\delta\phi \bigg|_{\partial^3}^{d=5} =& -\frac{r^4}{3r_{st}^3} f(r)\bigg(2\cos^2(\theta)r^2f(r)\partial_r^3\\
    \nonumber &+3\sin^2(\theta)\partial_r\partial_\theta^2\bigg) -\frac{r^3}{3r_{st}^3}\big(1+f(r)\big)\\
    &\times\bigg( 3\sin(\theta)\cos^2(\theta)  r^2f(r)\partial_\theta\partial_r^2 +\sin^3(\theta)\partial_\theta^3 \bigg),
\end{align}
where any overall coefficients of $\ell$ and $m$ have been absorbed into $n_\pm$.
For this expression all factors of $\ell(\ell+3)$ have been replaced by the radial EoM, anticipating that this will allow us to write the result purely in terms of the CKVs $\xi^i_{(P)}$ and $\xi^i_{(K)}$. In fact we find that,
\begin{align}
    K^{ijk} = \frac{1}{6}\big(\xi^i_{(K)}\xi^j_{(K)}\xi^k_{(K)}-\xi^i_{(P)}\xi^j_{(P)}\xi^k_{(P)}\big)  
\end{align}
though in all generality one should include a term $h^{(i}g^{jk)}$ analogous to the freedom given by $\alpha(x)$ in $d=4$ - a freedom which is then restricted by a rank 3 melodic condition. The pattern that emerges is fascinating to discover.
It is tempting to conjecture that the geometric origin of ladder operators in $d$ dimensions is a rank $d-2$ conformal Killing tensor of the effective metric which allows a decomposition as:
\begin{align}
    \nonumber K^{i_1,...i_{d-2}} &= \xi^{i_1}_{(K)}...\xi^{i_{d-2}}_{(K)}+(-1)^{d-2} \xi^{i_1}_{(P)}...\xi^{i_{d-2}}_{(P)} \\
    &+ h^{(i_1...i_{d-4}}g^{i_{d-3}i_{d-2})},
    \label{eq: conjecture}
\end{align}
up to some arbitrary normalization. The interchanging sign can be traced back to the minus in $\mathcal{A}_s^-$ in Eq. (\ref{eq: grand rec -}). 

\section{Discussion \& Conclusion}\label{sec: conclusion}

Killing tensors are useful as they yield conserved charges along geodesics which may be used to parametrize these in terms of constants of motion. Conformal Killing tensors also yield constants of motion, however only along null-geodesics and therefore only apply to manifolds whose metric is indefinite, e.g. Lorentzian manifolds. The concept of conformal Killing tensors is therefore not as powerful on manifolds of positive definite metric signatures, such as the effective metrics considered in this paper. Yet, we show explicitly that the concept of CKTs may still be fruitful for us in defining symmetries of the Laplacian, exemplifying the results originally derived by Eastwood \cite{eastwood2002highersymmetriesLaplacian}. 

The purpose of this paper has been to show how ladder operators in higher dimensions arise from reducible CKTs. As mentioned earlier, symmetries related to reducible Killing tensors may be seen as trivial as they simply come from the symmetries of their constituents. However, for melodic CKTs we see non-trivial symmetries emerge in terms of CKVs which are themselves not melodic. Thus, the symmetries of reducible CKTs are \emph{not} (necessarily) trivial in the same sense as those of reducible Killing tensors. In the discussion of Ref. \cite{berens2025geometricsymmetriesvanishingblack} they speculate that the geometrical origin of ladder operators in higher dimensions is to be found in symmetries generated by CKVs. This paper addresses this speculation and confirms it, though with the caveat that these symmetries are only indirectly generated by the CKVs in terms of outer products forming a CKT. 

A course for future investigations could be to apply what we have learned from the effective metric to the full Schwarzschild-Tangherlini metric. May the CKVs somehow be embedded into the higher dimensional space as approximate symmetries? If not, then how does time dependence spoil the result? 

Another open question which remains is if it can be proven in all generality that ladder operators in higher dimensions may be derived from the symmetry generated by the reducible tensor in Eq. (\ref{eq: conjecture}). Clearly a pattern reveals itself in terms of the decomposition of the CKTs when going to higher dimensions, but what lies behind it is yet to be understood.

In conclusion, we have investigated the relation between unit step ladder operators and conformal Killing vectors and shown that operators of such origin only exist in $d=3$. Nonetheless, ladder operators are known to exist in any number of dimensions, and we find that they generally operate in steps of $\pm(d-2)$. Subsequently we show explicitly in four spatial dimensions how the ladder operators arise from a reducible conformal Killing tensor. This CKT may be decomposed into a sum of outer products of conformal Killing vectors - the same vectors which sourced the ladder operators in $d=3$. The method developed to find the CKT sourcing the ladder operators in $d=4$ may be generalized to arbitrary $d$, though the algebra becomes increasingly tedious as $d$ increases. As a check, the corresponding rank 3 CKT in $d=5$ is found and compared to a sum of outer products of CKVs. This result we extrapolate and conjecture that the geometric origin of ladder operators in higher dimensions may be traced back to a symmetry of the Laplacian generated by a CKT which allows a decomposition given by Eq. (\ref{eq: conjecture}).

\begin{acknowledgments}
I would like to thank my thesis supervisor Poul Henrik Damgaard for enlightening discussions and critical questions.
\end{acknowledgments}
\begin{widetext}

\appendix

\section{Recursion relations of associated Legendre- and Gegenbauer polynomials}\label{app: rec rel}
When relating the transformation of $\phi$ generated by the CKV in Eq. (\ref{eq: CKV act on sc}) to the ladder operators, one needs to translate trigonometric functions and derivatives into properties of Gegenbauer polynomials which generalize the associated Legendre polynomials. The following recursion relations are used (recall $x=\cos\theta)$ \cite{szegö}:
\begin{align}
    \alpha C_\alpha^\beta(x) &= 2(\alpha+\beta-1)x C_{\alpha-1}^\beta (x)-(\alpha+2\beta-2)C_{\alpha-2}^\beta(x),\\
    (1-x^2)\partial_x C_\alpha^\beta &= \frac{1}{2(\alpha+\beta)}\bigg((\alpha+2\beta-1)(\alpha+2\beta)C_{\alpha-1}^\beta-\alpha(\alpha+1)C_{\alpha+1}^\beta\bigg),
\end{align}
which upon rearrangement and insertion of the $\sin^m\theta$ factor in the hyperspherical harmonics gives:
\begin{align}
    x(1-x^2)^{\frac{m}{2}}C_\ell &= \frac{(1-x^2)^{\frac{m}{2}}}{2\ell +d-2}\bigg((\ell-m+1)C_{\ell+1}+(\ell+m+d-3)C_{\ell-1}\bigg)\\
    (1-x^2)\partial_x\big((1-x^2)^{\frac{m}{2}}C_\ell\big) &= \frac{(1-x^2)^{\frac{m}{2}}}{2\ell +d-2}\bigg((\ell+m+d-3)(\ell+d-2)C_{\ell-1}-\ell(\ell-m+1)C_{\ell+1}\bigg),
\end{align}
where we write $C^{m+\frac{d-2}{2}}_{\ell-m} \equiv C_\ell$ to avoid clutter. 

In Sec. \ref{sec: ckt reconstruction} these relations are reversed to reconstruct the action of a CKT from the ladder operators. The following relations are then used:
\begin{align*}
    C_{\alpha+1}^\beta (x) &= \frac{1}{\alpha+1}\left( (\alpha+2\beta)xC^\beta_\alpha -(1-x^2)\partial_x C_{\alpha}^\beta \right),\\
    C_{\alpha-1}^\beta (x) &= \frac{1}{\alpha+2\beta-1}\left( \alpha xC^\beta_\alpha +(1-x^2)\partial_x C_{\alpha}^\beta \right).
\end{align*}
Including the extra factor of $\sin^m(\theta) = (1-x^2)^{m/2}$ and successively employing these relations then leads to the expressions in Eqs. (\ref{eq: grand rec -}), (\ref{eq: grand rec +}). 

\section{Example $d=5$}\label{App: 5d}
As stated towards the end of Sec. \ref{sec: ckt reconstruction}, we also found the explicit expression of $\delta\phi$ in $d=5$, which was used to check how the decomposition of the corresponding CKT behaves as $d$ increases. The expression found is:
\begin{align}
    \nonumber \delta\phi &= \sum_{\ell,m,...} \frac{(2\ell+3)n_-}{2(\ell+m)(\ell+m+1)(\ell+m+2)}\Bigg[ -\frac{r^4}{3r_s^3}f(r)\bigg( \cos\theta\big(5+35\cos(2\theta)+2\lambda\cos^2(\theta)\big)\partial_r \\
    \nonumber &+ 3\sin\theta\big( (5+7\cos(2\theta))\partial_r\partial_\theta+\sin(2\theta) \partial_\theta^2 \partial_r \big) \bigg) -\frac{r^3}{6r_{st}^3}\big(1+f(r)\big)\bigg(  3\cos\theta\big(5+2\lambda+(35+4\lambda)\cos(2\theta)\big) \\
    & +\sin\theta\big( (49+71\cos(2\theta)+6\lambda\cos^2(\theta))\partial_\theta + 30\sin\theta\cos\theta \partial_\theta^2 + 2\sin^2(\theta)\partial_\theta^3  \big) \bigg)\Bigg]\phi_\ell \mathcal{Y}_\ell^{m,m_1,...},
\end{align}
where we have defined $\lambda \equiv \ell(\ell+3)$ for ease of notation.

\end{widetext}
\nocite{*}

\bibliography{refs}

\end{document}